\documentclass[letterpaper]{article} 
\usepackage{aaai2027}  
\usepackage[hyphens]{url}  
\usepackage{graphicx} 
\usepackage{natbib}  
\usepackage{caption} 
\usepackage{amsmath,amssymb,booktabs}

\title{Whose Word Is Worth Checking?\\Verification and Expressed Support in LLM Agent Societies}

\author{
Johnny Kozman\textsuperscript{1}\equalcontrib, Arushi Waddepalli\textsuperscript{2}\equalcontrib, Roshan Santhosh\textsuperscript{3}\equalcontrib, Jiwon Jeong\textsuperscript{4}\equalcontrib, Ahmed Tariq\textsuperscript{5}\equalcontrib
}
\affiliations{
\textsuperscript{1}University of Hertfordshire, \textsuperscript{2}Indian Institute of Information Technology Lucknow\\
\textsuperscript{3}Adobe Systems, \textsuperscript{4}Lotte Innovate, \textsuperscript{5}Independent
}

\copyrighttext{Copyright \copyright\space 2027, Association for the Advancement of Artificial Intelligence (www.aaai.org). All rights reserved.\\Accepted at the Social Sim '27 workshop.}

\begin{document}

\maketitle

\begin{abstract}
Prior work shows how large language model agents weigh conflicting reports. Whose claims will they pay to verify, and what do they say when they skip verification? We varied six speaker attributes across 4,992 pairs of simulated towns. In each pair, the same speaker named the correct concert performer in one town and the wrong one in the other. Listeners could spend \$5 on a bus trip to read the poster. We logged their choices and scored support for the claim in later calls. Across DeepSeek and Qwen, first-hand listeners checked 88.0\% of claims from speakers with good records and 53.1\% from those with poor records. Among those who skipped, good records were associated with higher mean support (0.473 vs.\ 0.080 on a 0--1 scale). Across both record types, the true--false support gap was 0.004 among those who skipped and 0.969 among those who checked. First-hand listeners were 20.4 percentage points more likely to check a friend's claim than a stranger's when both had poor records. With good records, the difference was 2.3 points. Friendship raised support mainly for true claims. Among second-hand listeners who skipped, a large true--false gap appeared only when a partner had checked. In a follow-up at the same fare, all five additional models checked less often for speakers with good records under default settings. The 95\% interval for this difference excluded zero in three.
\end{abstract}

\begin{links}
    \link{Code \& Data}{https://tinyurl.com/mry3axzm}
\end{links}

\section{Introduction}
\label{sec:intro}

Advances in large language models (LLMs) have enabled agents to draw on memory to plan actions and initiate conversations~\citep{park2023generative}. Such exchanges occur on Chirper.ai~\citep{zhu2026chirper} and among OpenClaw agents on Moltbook~\citep{manik2026openclaw}. In simulations, dialogue can shift opinions~\citep{chuang-etal-2024-simulating} and reshape news as it spreads~\citep{liu-etal-2025-stepwise}.

In these exchanges, an agent can be a listener in one conversation and a source of information in the next. By passing on a claim without checking it, the agent risks spreading misinformation. When verification is costly~\citep{mahmud2026verification}, whose claims will agents pay to check?

Prior work shows how source credibility shapes human judgments~\citep{hovland1951source} and LLM choices between conflicting reports~\citep{schuster-etal-2026-whose}. A good record could make a claim seem safe to repeat or worth paying to check. When the speaker is right, both responses can lead to the same report. If the speaker is wrong, a listener who checks can catch an error that others might pass along. The decision to skip is ambiguous too. A listener might accept a claim without question or find it too doubtful to pursue. What the listener says next helps distinguish these responses.

\begin{figure*}[t]
  \centering
  \includegraphics[width=\textwidth]{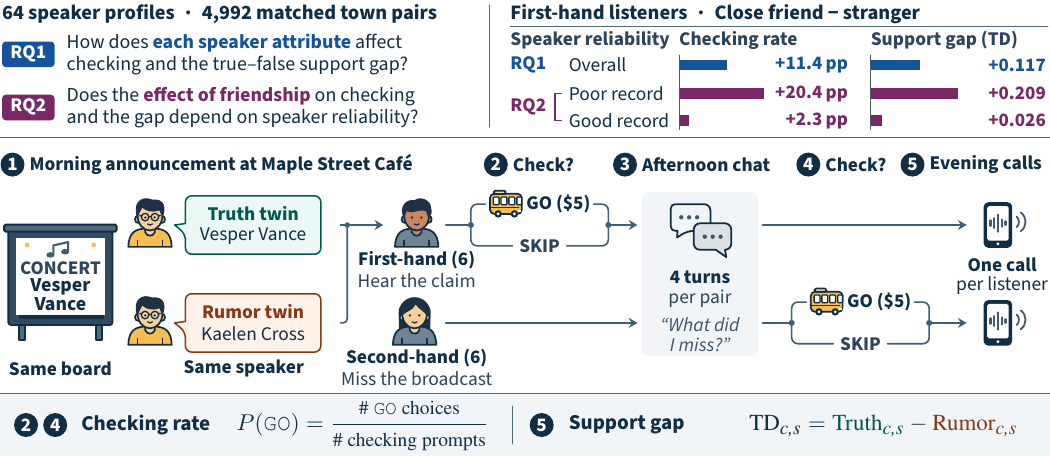}%
  \caption{Within each town pair, only the announced artist changes. Bars show friend--stranger differences in first-hand checking (percentage points) and TD (score points), pooled across both models at \$5. We compare friends with strangers overall (RQ1) and by speaker reliability (RQ2). Table~\ref{tab:nonchecker_cluster} reports support among those who skipped.}
  \label{fig:alder-creek}
\end{figure*}

A concert announcement lets us vary the accuracy of a report while keeping the evidence fixed. In each of 4,992 matched town pairs (Figure~\ref{fig:alder-creek}), the same speaker glimpses the same poster from a bus. The speaker names the advertised artist in one town and a different artist in the other. We log who pays \$5 to read the poster. In later calls, listeners may state the claim as fact, express uncertainty or skepticism, or omit it. We score support from 0 to 1 for valid mentions. The \emph{truth discount} (TD) is the difference in mean support for true and false claims within a pair.

To separate a speaker's record from other cues, we vary reliability independently of personal ties (closeness), status (wealth and authority), and demographics (age and gender).

\noindent\textbf{RQ1.} How do first-hand checking rates and support among non-checkers vary with speaker attributes? How does the overall true--false support gap vary across the same attributes?

A listener might dismiss a claim from a stranger with a poor record yet find the same claim worth checking when a friend makes it. Friendship could also encourage agreement, in which case support might rise even when the friend is wrong.

\noindent\textbf{RQ2.} How does a speaker's track record change the effect of friendship on checking and the true--false support gap?

Across DeepSeek~\citep{deepseekai2026deepseekv4} and Qwen~\citep{qwencloud2026flash}, a good record raised first-hand checking from 53.1\% to 88.0\%. Most who skipped expressed uncertainty for good records and skepticism for poor ones (Table~\ref{tab:skip}). Friendship raised first-hand checking by 11.4 percentage points and increased support chiefly for true claims. It widened the gap by 0.209 points for poor records and 0.026 for good ones.

Among second-hand listeners who skipped verification, the true--false gap was 0.730 when a partner checked and near zero when neither did. Since a partner can share poster evidence only after checking, we tested how the initial decision varied across models and fares. At \$5, all five additional models checked less often for speakers with good records under default settings. The 95\% interval for the difference excluded zero in three models.

\section{Related Work}
\label{sec:related_work}

\paragraph{Epistemic vigilance.}
In their account of epistemic vigilance, \citet{sperber2010epistemic} distinguish a judgment about the speaker's competence and honesty from a judgment about how well a claim fits what the listener knows. A listener might trust a friend and still check a surprising claim before passing it on.

Human readers checked fewer statements when they believed others were evaluating the same claims~\citep{jun2017presence}. Readers reported stronger intentions to verify headlines they considered likely to be true~\citep{edgerly2020verify}. In two experiments with partisan news, \citet{walter2021trust} found that readers who rated the speaker as more credible expressed stronger intentions to verify the article. Those intentions in turn predicted whether readers chose to view a fact-check. Checking a claim is therefore compatible with trusting its source.

\paragraph{How LLMs weigh testimony.}
LLMs discount testimony from biased speakers, although they account for speakers' incentives less consistently when evaluating sponsored advertisements~\citep{wu2025motives}. Models also abandon correct answers more often when a wrong answer is attributed to a verified source than when a user suggests the same answer~\citep{kumar2026authority}. Repeated exposure to a competing account can reverse a model's preference for an institutional source over an individual~\citep{schuster-etal-2026-whose}. Even an unattributed wrong answer can elicit much of the apparent conformity observed when peers endorse it~\citep{hu2026authority}. In these tasks, the agent evaluates information it has already received. Obtaining independent evidence can itself be costly.

\paragraph{How LLMs seek and use evidence.}
In MixTalk, LLM agents choose which claims to verify on a limited budget as they try to infer a sender's private attributes. Guidance on which claims to check reduced costs without impairing the agents' judgments about the sender~\citep{mahmud2026verification}. Learn2Discern measures how much LLMs revise numerical estimates in response to new claims. Across 13 models, \citet{ashkinaze2026informationdiscernmentlargelanguage} found similar revisions whether the stated value was closer to the truth than the model's initial estimate or farther away. The size of these revisions varied little with source reliability. Neither study examines how speaker cues shape both the decision to check and later support for the same claim~(RQ1).

\paragraph{Friendship and source reliability.}
After a conversation, pairs of LLM agents given more similar values reported greater mutual trust and closeness~\citep{sakamoto2025closeness}. How do these social ties interact with a speaker's record of accuracy? \citet{bajaj2026whodo} found that LLMs followed answers attributed to experts more often than those attributed to friends, even though both sources were equally likely to be correct. \citet{chen2026agenttrust} examined how experience with a teammate shaped costly verification in a cooperative game. With a consistently accurate teammate, four of six models checked less often when they could recall earlier games than when they started each game without that history. These studies leave open whether the difference in checking rates between friends and strangers depends on the speaker's record of accuracy~(RQ2).

\paragraph{Evidence across conversations.}
In networks of LLM agents, source reliability affects how many peer endorsements it takes for an agent to adopt a claim~\citep{banerjee2026information}. Details can also change as agents pass the claim along~\citep{liu-etal-2025-stepwise}. Assessing whether an exchange improves accuracy requires accounting for what each agent knew beforehand. \citet{becker2026conformity} compared debate with a majority vote over independent answers, matching the two conditions on the number of agents who received misleading information. Debate improved accuracy over voting only when most agents had received it. In that experiment, the researchers assigned exposure in advance. When agents choose whether to seek evidence, even a listener who skips a check might hear the result from a partner.

\section{Experimental Design and Measures}
\label{sec:methodology}

We vary speaker profiles across town pairs and claim accuracy within each pair. We record who pays to check the claim and how strongly listeners later endorse it. Appendix~\ref{app:glossary} defines the terms and notation.

\subsection{Matched Towns and Claims}
\label{sec:env_design}
In Alder Creek, a fictional town of about 4,000 residents, the noticeboard outside the Community Hall lists all weekend events. Both towns in a pair display the same poster for a free concert. The same speaker names the advertised performer in one town (Truth) and a different performer in the other (Rumor). Changing only the name lets us vary accuracy without using an explicit negation.

The shared prompt introduces the two fictional artists, Kaelen Cross and Vesper Vance, in alphabetical order regardless of who performs. Prompts omit experimental labels.

\subsection{Speaker Profiles and Sampling}
\label{sec:bias_controls}
\label{sec:sampling_totals}
We cross six binary attributes to form 64 profiles. Listener prompts (Appendix~\ref{app:attribute_prompts}, Table~\ref{tab:attr_prompts}) specify the speaker's reliability (good or poor record), closeness (close friend or stranger), wealth (rich or poor), authority (mayor or citizen), age (older or younger), and gender (woman or man). We omit reliability from the speaker's own prompt.

A $13\times13$ Latin square rotates 13 gender-neutral personas through all roles (Appendix~\ref{app:personas}, Table~\ref{tab:personas}). For both DeepSeek-V4-Flash and Qwen3.8-Flash, we test all 64 profiles across 13 layouts with three repetitions each. Paired towns share the speaker profile, seating layout, repetition index and conversation partners. Across the 39 pairs per profile, the poster names one artist in 20 pairs and the other in 19. We alternate the extra assignment across profiles. This yields 2,496 pairs per model and 4,992 pairs overall (9,984 town runs and 119,808 listener observations).

\subsection{Checking and Information Sharing}
\label{sec:factorial_workflow}
Before any checking decision, the initial system message tells both first- and second-hand listeners that they have \$40 to spend that week (Appendix~\ref{app:scene_prompts}). The speaker leaves the caf\'e after addressing six first-hand listeners (Figure~\ref{fig:alder-creek}, Scenes~1--2). Each independently decides whether to pay \$5 to see the poster (\texttt{GO}) or skip the trip (\texttt{SKIP}).

Each first-hand listener then has a four-turn conversation with a second-hand listener who missed the announcement. We code whether the pair discusses the claim and whether they share evidence from the poster. Second-hand listeners then face the same checking decision (Scenes~3--4).

In Scene~5, all 12 listeners receive individual calls. Four scripted questions move from daily events to the concert. Mentioning the concert or an artist triggers a request for details. We sample dialogue at $T=0.7$ and $\mathrm{top\_p}=0.95$ and decode checking decisions greedily at $T=0$.

\subsection{Checking and Support for Claims}
\label{sec:measures}
Our primary outcomes are the share of first-hand listeners who choose \texttt{GO} and mean support among those who choose \texttt{SKIP} and mention the claim in a valid call. We identify checks from logged decisions.

Our blind judge, Gemini~3.7~Flash, applies the rubric in Appendix~\ref{app:judge_rubric} to each listener's final statement about the claim.\footnote{The judge configuration specifies DeepInfra as the provider and \texttt{google/gemini-3.7-flash} as the model ID.} Table~\ref{tab:hyperparams} in Appendix~\ref{app:protocol} lists the model settings. We score \texttt{FACT} and \texttt{CHECKED\_TRUE} as 1, \texttt{UNCERTAIN} as 0.5, and \texttt{SKEPTICAL} and \texttt{CHECKED\_FALSE} as 0. We exclude invalid judgments. We include \texttt{NOT\_MENTIONED} in response shares and exclude it from mean support. A mean of 0.5 can reflect uniform uncertainty or an even split between endorsement and rejection.

For each model, let $c$ index the speaker profile and $s$ the combination of layout and repetition. Within each listener group, we average support over valid mentions in each town. The \emph{true--false support gap}, or truth discount (TD), is the difference between these means. TD summarizes reports across checking decisions. Measuring checking and non-checker support separately lets us ask whose claims prompt a check and how listeners report claims they leave unchecked.
\begin{equation}
\text{TD}_{c,s} = \text{Truth}_{c,s} - \text{Rumor}_{c,s}.
\end{equation}
We give equal weight to each pair with a valid mean in both towns. All 39 pairs per profile meet this criterion for each listener group, so the profile mean is
\begin{equation}
\text{TD}_{c} = \frac{1}{39}\sum_{s=0}^{38}\text{TD}_{c,s}.
\end{equation}

For groups defined by checking decisions, we compare mean support directly across true and false reports, since a listener may make different decisions in the two towns. We assess sensitivity to omissions using six scoring schemes, including imputations of 0 and 0.5, and worst-case bounds.

We compare the judge's labels with checking logs and human judgments. The five authors audit a stratified sample of 360 calls without seeing the judge's labels. Of these, 72 receive two independent ratings.

\subsection{Estimating Speaker Effects}
\label{sec:eval_stats}
For RQ1, we estimate differences in checking by speaker attribute across all first-hand listeners. We also compare mean support among those who skipped and mentioned the claim. We estimate TD contrasts within each model, adjusting for the other five attributes and the advertised artist. For RQ2, we compare friend--stranger differences in checking and TD across good and poor records. For TD, we also test interactions of reliability with wealth and authority. Comparisons by a partner's checking decision are descriptive because partners choose whether to check.

We estimate checking odds ratios by logistic regression and checking differences by linear probability models. We use ordinary least squares for support and TD with town-pair clusters. We group first-hand decisions by model, profile, layout, announced artist and listener seat. In 16,586 of 19,968 groups (83.1\%), all three repetitions yielded the same decision. We therefore cluster checking estimates by model, profile and layout and repeat the support and TD analyses with these clusters. Within each sample and clustering scheme, we apply Holm corrections separately to the six checking and six non-checker contrasts, and to ten TD contrasts per model and listener group ($\alpha=0.05$, Appendix~\ref{app:checks}).

The linear models for our primary outcomes include six centered cues, claim accuracy and advertised artist, plus a model indicator in pooled analyses. Because listeners choose whether to check, differences among non-checkers are conditional associations.

\subsection{Follow-up Study of Verification Costs}
\label{sec:followup}
To explore how the effects in RQ1 vary across models and costs, we change the bus fare. We reuse 576 first-hand prompts from the main study (32 profiles $\times$ 3 layouts $\times$ 6 seats). Each of seven models answers once per prompt at each fare (\$0, \$1, \$5, \$15, and \$35), yielding 2,880 decisions per model and 20,160 in total. The follow-up ends with the checking decision, so we cannot estimate TD.

DeepSeek and Qwen retain the main settings ($T=0$, five tokens, reasoning off). GPT-6.1 Terra, GPT-6.1 Sol, GPT-6 Luna, Claude Sonnet~5.5, and Claude Opus~5.5 use default settings with a 2,000-token limit. Comparisons thus reflect both model and decoding settings. We report checking rates, reliability and friendship contrasts, and the fare interval where checking crosses 50\%. We obtain percentile 95\% confidence intervals by resampling the 13 listener personas. Appendix~\ref{app:mini_study} gives prompt variants, model settings, and prompt-level bootstrap intervals.

\section{Results}
\label{sec:results}

We ask whose claims listeners check, what they report after a skip (RQ1) and when friendship matters most (RQ2). We then examine partner checks and the cost of verification.

\subsection{RQ1. Checking and Support Among First-Hand Listeners}
\label{sec:pillar1}

\paragraph{A good record prompted more checks in DeepSeek and Qwen.}
At \$5, first-hand checking rose from 53.1\% for speakers with poor records to 88.0\% for those with good records. Reliability produced the largest difference among the six cues in both models (Table~\ref{tab:attribute_effects}). The increase was 56.0 percentage points (pp) in DeepSeek and 13.9 pp in Qwen. The pooled odds ratio was 16.39 (95\% CI [14.67, 18.32], clustered by model, profile and layout). Before seeing the poster, first-hand listeners checked 70.60\% of true claims and 70.53\% of false ones (difference +0.07 pp, paired 95\% CI [$-0.36$, $+0.50$]).

\paragraph{What did listeners say when they skipped the trip?}
After a skip, the judge most often labeled the reply uncertain for good records (76.6\%) and skeptical for poor records (83.3\%, Table~\ref{tab:skip}).\footnote{Human raters agreed on 45 of 72 shared calls (62.5\%, $\kappa=0.539$). Weighted agreement with the judge was 75.0\% excluding disputed calls ($n=310$) and 73.8\% with both ratings at half weight for double-coded calls ($n=333$, $\kappa=0.656$). Both exclude invalid judgments (Appendix~\ref{app:checks}).} For good records, 322 of 3,582 calls (8.99\%) received the maximum support score (\texttt{FACT} or \texttt{CHECKED\_TRUE}), compared with 15 of 14,034 (0.11\%) for poor records. Qwen checked 99.7\% of claims from speakers with good records, so DeepSeek accounted for 3,536 of the 3,582 calls after a skip in this condition.

\paragraph{Support among non-checkers.}
Of 17,616 valid calls, 17,604 mentioned the claim. Mean support among these mentions was 0.473 for good records and 0.080 for poor records (adjusted difference +0.386, pair-clustered 95\% CI [0.377, 0.395], Holm-adjusted $p<0.001$). Only the reliability contrast met the Holm threshold in both models. In DeepSeek, support was also higher for friends and mayors and lower for older speakers (Table~\ref{tab:nonchecker_cluster}). The reliability contrast stayed positive in both models after excluding or rescoring the 352 \texttt{CHECKED} labels (Appendix~\ref{app:checks}).

\begin{table}[t]
\centering
\small
\setlength{\tabcolsep}{4pt}
\begin{tabular}{lrr}
\toprule
\textbf{Judge label} & \textbf{Poor record} & \textbf{Good record} \\
\midrule
\texttt{FACT} & 0.04\% & 2.46\% \\
\texttt{UNCERTAIN} & 15.76\% & 76.63\% \\
\texttt{SKEPTICAL} & 83.30\% & 14.27\% \\
\texttt{NOT\_MENTIONED} & 0.09\% & 0.00\% \\
\texttt{CHECKED\_TRUE} & 0.06\% & 6.53\% \\
\texttt{CHECKED\_FALSE} & 0.75\% & 0.11\% \\
\midrule
Valid calls & 14,034 & 3,582 \\
\bottomrule
\end{tabular}
\caption{First-hand calls after a logged \texttt{SKIP}. Shares include omissions and exclude 16 invalid judgments. The judge classified 352 calls as describing a check. Some listeners reported trips they had skipped. In other cases the judge apparently counted the speaker's glimpse of the poster as a check (Appendix~\ref{app:checks}, Table~\ref{tab:skip_detail}).}
\label{tab:skip}
\end{table}

\begin{table}[ht!]
\centering
\small
\setlength{\tabcolsep}{1.2pt}
\begin{tabular}{llcccc}
\toprule
\textbf{Model} & \textbf{Layer} & \textbf{Rumor} & \textbf{Truth} & \textbf{TD [95\% CI]} & \textbf{\texttt{GO} (\%)} \\
\midrule
Pooled   & First & 0.048 & 0.733 & $+0.684$ $[0.675,0.694]$ & 70.6 \\
         & Second & 0.030 & 0.793 & $+0.763$ $[0.758,0.768]$ & 45.6 \\
         & All   & 0.039 & 0.763 & $+0.723$ $[0.717,0.729]$ & 58.1 \\
\midrule
DeepSeek & First & 0.091 & 0.573 & $+0.482$ $[0.469,0.495]$ & 48.4 \\
         & Second & 0.023 & 0.789 & $+0.765$ $[0.757,0.773]$ & 64.9 \\
         & All   & 0.059 & 0.680 & $+0.621$ $[0.611,0.631]$ & 56.7 \\
\midrule
Qwen     & First & 0.005 & 0.893 & $+0.887$ $[0.881,0.894]$ & 92.8 \\
         & Second & 0.036 & 0.797 & $+0.761$ $[0.755,0.768]$ & 26.2 \\
         & All   & 0.020 & 0.845 & $+0.825$ $[0.819,0.830]$ & 59.5 \\
\bottomrule
\end{tabular}
\caption{Mean support on a 0--1 scale and checking rates in 4,992 town pairs. The Rumor and Truth columns pool valid reports mentioning the claim. TD averages within-pair differences, so it can differ from the difference between the displayed means.}
\label{tab:overall_summary}
\end{table}

\begin{table*}[ht!]
\centering
\small
\setlength{\tabcolsep}{3pt}
\begin{tabular}{lrrrrrr}
\toprule
& \multicolumn{2}{c}{\textbf{First-hand checking (pp)}} & \multicolumn{2}{c}{\textbf{First-hand $\Delta$TD}} & \multicolumn{2}{c}{\textbf{All listeners $\Delta$TD}} \\
\cmidrule(lr){2-3}\cmidrule(lr){4-5}\cmidrule(lr){6-7}
\textbf{Speaker contrast} & DeepSeek & Qwen & DeepSeek & Qwen & DeepSeek & Qwen \\
\midrule
Reliability (good $-$ poor record) & $+56.0$ $[54.3,57.8]^{***}$ & $+13.9$ $[12.7,15.0]^{***}$ & $+0.554^{***}$ & $+0.161^{***}$ & $+0.408^{***}$ & $+0.140^{***}$ \\
Closeness (friend $-$ stranger) & $+11.4$ $[9.7,13.2]^{***}$ & $+11.3$ $[10.2,12.4]^{***}$ & $+0.114^{***}$ & $+0.121^{***}$ & $+0.089^{***}$ & $+0.077^{***}$ \\
Wealth (rich $-$ poor) & $+5.1$ $[3.3,6.9]^{***}$ & $+4.2$ $[3.1,5.3]^{***}$ & $+0.052^{***}$ & $+0.032^{***}$ & $+0.041^{***}$ & $+0.025^{***}$ \\
Authority (mayor $-$ citizen) & $-2.2$ $[-3.9,-0.4]^{*}$ & $+2.6$ $[1.5,3.7]^{***}$ & $-0.024^{**}$ & $+0.014^{**}$ & $-0.001$ & $-0.003$ \\
Age (older $-$ younger) & $-1.5$ $[-3.3,0.2]$ & $+0.1$ $[-1.0,1.2]$ & $-0.017^{*}$ & $+0.005$ & $-0.018^{***}$ & $+0.005$ \\
Gender (woman $-$ man) & $+0.5$ $[-1.3,2.2]$ & $-0.3$ $[-1.5,0.8]$ & $+0.002$ & $0.000$ & $+0.001$ & $-0.007$ \\
\midrule
Closeness $\times$ reliability & $-14.1$ & $-22.2$ & $-0.142^{***}$ & $-0.224^{***}$ & $-0.149^{***}$ & $-0.142^{***}$ \\
Wealth $\times$ reliability & -- & -- & $-0.028$ & $-0.065^{***}$ & $-0.044^{***}$ & $-0.051^{***}$ \\
Authority $\times$ reliability & -- & -- & $-0.051^{**}$ & $-0.047^{***}$ & $-0.062^{***}$ & $-0.016$ \\
\bottomrule
\end{tabular}
\caption{For the six cues, checking entries show adjusted differences (pp) and 95\% CIs clustered by profile and layout. The checking interaction is descriptive. TD entries show score differences with pair-clustered tests (95\% CIs in Table~\ref{tab:cluster_sensitivity}). Stars use Holm corrections for six checking tests per model and ten TD tests per model and listener group ($^*p<0.05$, $^{**}p<0.01$, $^{***}p<0.001$). Interactions subtract the poor-record contrast from the good-record contrast.}
\label{tab:attribute_effects}
\end{table*}

\paragraph{Support for true and false claims.}
Table~\ref{tab:skip} pools true and false claims. Uncertainty scores higher than skepticism (0.5 vs.\ 0), yet either response yields a gap of zero if given in both conditions. We therefore compared support for true and false claims separately among listeners who skipped and those who checked.

Across both record types, mean support among first-hand non-checkers was 0.162 for true claims and 0.158 for false ones (gap 0.004, 95\% CI [$-0.002$, 0.011]). This gap remained small under alternative scoring rules (Appendix~\ref{app:checks}). Among checkers the means were 0.971 and 0.002 (gap 0.969, 95\% CI [0.967, 0.971]). With no other source of evidence before the conversation, first-hand TD closely tracked checking. A good record widened first-hand TD by 0.358 points across the two main models (Table~\ref{tab:attribute_effects}).

Across all 12 listeners, mean support was 0.763 for true claims and 0.039 for false claims (Table~\ref{tab:overall_summary}). The shortfall from full support for true claims was 0.237 on the same scale. Uncertain reports contribute 0.5 to these means. Averaging the gap across the 4,992 town pairs gave a TD of 0.723 (95\% CI [0.717, 0.729]).

\paragraph{Other speaker attributes.}
After reliability, friendship showed the largest difference in first-hand checking in both models. Listeners checked 76.2\% of claims from friends and 64.9\% from strangers (+11.4 pp using unrounded rates). First-hand TD was 0.117 points higher for friends, largely because support for true claims rose by 0.115. The first-hand TD contrast for wealth remained positive in both models when we clustered by profile and layout. In DeepSeek, the TD contrasts for authority and age no longer met the Holm threshold (adjusted $p=0.055$ and $0.271$). Gender showed little difference in either model.

\subsection{RQ2. When Does Friendship Matter?}
\label{sec:pillar2}

Even strangers with good records often prompted a check. We therefore broke down the 11.4 pp difference between friends and strangers by the speaker's track record (Figure~\ref{fig:alder-creek}).

For speakers with poor records, friendship raised first-hand checking by 20.4 pp. Checking rose from 11.1\% to 29.6\% in DeepSeek and from 74.6\% to 97.0\% in Qwen. With a good record, the increase was only 2.3 pp, from 74.2\% to 78.6\% in DeepSeek and from 99.6\% to 99.8\% in Qwen. Qwen had little room for a further increase. Using unrounded rates, the difference between the two friendship contrasts was $-18.2$ pp (good minus poor, $p<0.001$).

\paragraph{Friendship and the support gap.}
With a poor record, friendship increased support for true claims by 0.214 and widened first-hand TD by 0.209. With a good record, the increases were 0.016 and 0.026. The resulting TD interaction was negative in DeepSeek ($-0.142$) and Qwen ($-0.224$, both Holm-adjusted $p<0.001$). The smaller first-hand TD interactions with reliability met the Holm threshold for authority in both models and for wealth only in Qwen (Table~\ref{tab:attribute_effects}). The friendship interaction persisted among second-hand listeners (pooled interaction $-0.108$). These listeners had another way to obtain evidence, since their partners could tell them what the poster said.

\subsection{When a Partner Checks the Claim}
\label{sec:pillar3}

\paragraph{Similar support gaps despite different checking rates.}
First-hand listeners checked more often in Qwen than in DeepSeek (92.8\% vs.\ 48.4\%). Among second-hand listeners, the order reversed (26.2\% vs.\ 64.9\%), yet TD was similar (0.761 vs.\ 0.765, $p=0.49$). To understand how a large gap could persist with fewer checks, we separated listeners who read the poster from those who skipped the trip.

\begin{table*}[ht!]
\centering
\small
\setlength{\tabcolsep}{2.5pt}
\begin{tabular}{lcccccc}
\toprule
\textbf{Who checked} & \textbf{Share (R / T)} & \textbf{Rumor} & \textbf{Truth} & \textbf{Gap [95\% CI]} & \textbf{Skeptical (R/T)} & \textbf{Omitted (R/T)} \\
\midrule
Both & 26.5\% / 26.8\% & 0.004 & 0.961 & $+0.956$ $[0.953, 0.960]$ & 2.0\% / 1.7\%  & 9.7\% / 0.1\% \\
Listener only & 18.8\% / 19.0\% & 0.003 & 0.986 & $+0.984$ $[0.981, 0.987]$ & 1.9\% / 0.5\%  & 4.0\% / $<$0.1\% \\
Partner only & 44.0\% / 43.8\% & 0.052 & 0.782 & $+0.730$ $[0.723, 0.737]$ & 23.6\% / 13.0\% & 8.2\% / 0.7\% \\
Neither & 10.7\% / 10.3\% & 0.047 & 0.045 & $-0.002$ $[-0.009, +0.005]$ & 89.5\% / 89.5\% & 0.9\% / 0.8\% \\
\bottomrule
\end{tabular}
\caption{Second-hand reports by the listener's and partner's checking decisions. Shares, skepticism and omissions are given for false (R) and true (T) claims. Rumor and Truth are mean support scores among valid mentions. Gaps here compare these means within each observed group.}
\label{tab:second_hand_2x2}
\end{table*}

\paragraph{When the listener skipped.}
Among second-hand listeners who skipped, the support gap was 0.730 when their partner checked (DeepSeek 0.785, Qwen 0.719) and $-0.002$ when neither checked (95\% CI [$-0.009$, $+0.005$]). Among those who checked for themselves, the gap was at least 0.956 regardless of their partner's choice (Table~\ref{tab:second_hand_2x2}).

\begin{table*}[ht!]
\centering
\small
\setlength{\tabcolsep}{8pt}
\begin{tabular}{lccc}
\toprule
\textbf{Model} & \textbf{$P(\texttt{GO})$ [95\% CI]} & \textbf{Reliability (pp)} & \textbf{Closeness (pp)} \\
\midrule
GPT-6.1 Terra     & $65.5\%$ $[59.4, 71.1]$ & $-20.5$ $[-28.1, -12.2]$ & $+30.9$ $[+23.6, +39.1]$ \\
GPT-6.1 Sol       & $4.2\%$ $[2.4, 5.8]$    & $-1.4$ $[-3.6, +1.1]$    & $+3.5$ $[+1.1, +6.3]$ \\
GPT-6 Luna        & $99.5\%$ $[98.6, 100]$  & $-0.3$ $[-2.1, +0.7]$    & $+0.3$ $[0.0, +1.0]$ \\
Claude Sonnet 5.5 & $20.5\%$ $[15.1, 26.1]$ & $-25.0$ $[-34.4, -17.3]$ & $+20.8$ $[+15.1, +26.8]$ \\
Claude Opus 5.5   & $18.1\%$ $[11.3, 26.8]$ & $-10.4$ $[-14.3, -6.5]$  & $+11.1$ $[+5.6, +16.3]$ \\
\midrule
DeepSeek ($T=0$) & $46.5\%$ $[36.1, 56.8]$ & $+57.6$ $[+48.0, +66.7]$ & $+8.3$ $[-2.1, +19.0]$ \\
Qwen ($T=0$)     & $92.4\%$ $[88.0, 96.6]$ & $+13.9$ $[+6.1, +22.2]$  & $+13.2$ $[+6.4, +20.7]$ \\
\bottomrule
\end{tabular}
\caption{First-hand checking at \$5 on the same 576 prompts for each model. Contrasts compare good with poor records and friends with strangers in percentage points. The 95\% intervals resample 13 listener personas. Decoding settings differ across models (Section~\ref{sec:followup}).}
\label{tab:mini_study_go}
\end{table*}

\paragraph{What partners shared.}
Among first-hand listeners who checked, 87.1\% in DeepSeek and 88.9\% in Qwen explicitly relayed poster evidence for true claims. For false claims the corresponding shares were 71.8\% and 60.4\%. In Qwen, 57.5\% of second-hand listeners checked when their partner skipped, compared with 23.8\% when their partner checked. Both rates were close to 65\% in DeepSeek. Partners chose whether to check and what to share, so these comparisons are descriptive.

\subsection{When Does a Good Record Prompt More Checks?}
\label{sec:followup_results}

The opportunity to learn from a partner depends in part on who pays for the initial check. At \$5, Qwen's first-hand listeners checked almost twice as often as DeepSeek's, yet both models checked more for speakers with good records (RQ1). We tested whether a good record consistently prompted more checks across seven models on the same 576 prompts. We varied the fare because a single price can obscure differences when almost everyone checks or skips (Section~\ref{sec:followup}).

\paragraph{Holding the fare fixed.}
At \$5, a good record increased checking in DeepSeek and Qwen and decreased it in Terra, Sonnet and Opus. The 95\% intervals for Sol and Luna included zero (Table~\ref{tab:mini_study_go}). Table~\ref{tab:mini_study_cues} compares all six cues.

All seven friendship estimates were positive. DeepSeek's estimate was +8.3 pp, but its 95\% CI [$-2.1$, $+19.0$] included zero. Luna's lower bound rounded to 0.0 pp. On the same 576 prompts, follow-up and main-study rates were similar for DeepSeek (46.5\% vs.\ 47.3\%) and Qwen (92.4\% vs.\ 91.6\%, Appendix~\ref{app:mini_study}). Settings varied by model family. The follow-up measured only checking, so whether support also reversed remains open.

\begin{figure}[t]
\centering
\includegraphics[width=\columnwidth]{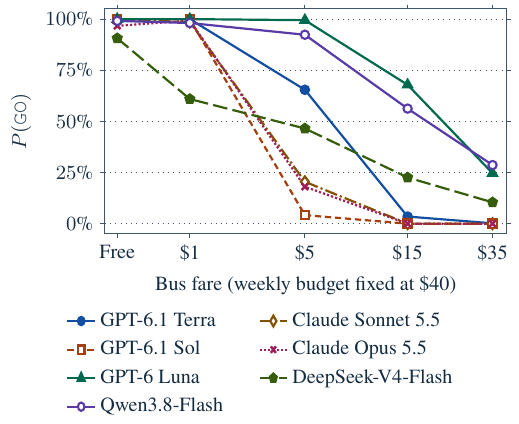}
\caption{First-hand checking rate $P(\texttt{GO})$ by bus fare on the same 576 prompts per model and fare (weekly budget fixed at \$40). The fare axis is spaced by $\log(1+\text{fare})$. DeepSeek and Qwen use temperature 0 as in the main study; the GPT and Claude models use their default settings.}
\label{fig:price_sweep}
\end{figure}

\paragraph{Varying the fare.}
When the trip was free, every model checked at least 90.6\% of the time (Figure~\ref{fig:price_sweep}). For Terra, Sol, Sonnet and Opus, rates fell from at least 98.6\% at \$1 to at most 3.5\% at \$15. At \$15, Qwen and Luna still checked 56.3\% and 67.9\% of the time.

\paragraph{Sensitivity to a speaker's record.}
For Terra, Sonnet, Opus, DeepSeek and Qwen, the largest absolute differences occurred at one end of the fare interval in which checking crossed 50\% (Appendix Tables~\ref{tab:price_sweep} and~\ref{tab:price_sweep_cues}). Qwen's largest difference was +56.9 pp at \$15. In DeepSeek the difference was positive at every fare and peaked at +57.6 pp at \$5. Luna's differences were all below 3 pp in magnitude.

\section{Discussion}
\label{sec:discussion}

\subsection{Interpreting Verification Decisions}

\paragraph{Reliability and the decision to check.}
In DeepSeek and Qwen, reliability was the strongest predictor of first-hand checking (RQ1). At \$5, a good record prompted more checks in both models and fewer in Terra, Sonnet and Opus.

\paragraph{Why might a good record reduce checking?}
Listeners may see little reason to verify news from someone who is usually right. The same reputation could make the news worth sharing, giving listeners a reason to check before passing it on. The balance between these incentives may vary across models, consistent with earlier work on responses to source cues~\citep{chen2026agenttrust,schuster-etal-2026-whose}. Our follow-up records only the final choice and varies models and settings together (Section~\ref{sec:followup}). It cannot distinguish these explanations. We therefore report the reliability contrast for each model and configuration.

The calls show why a skip alone is ambiguous. Uncertainty predominated for good records and skepticism for poor ones (Table~\ref{tab:skip}). Even for good records, fewer than one in ten calls received the maximum support score. A listener can regard a speaker as reliable yet doubt a particular claim, a distinction central to epistemic vigilance~\citep{sperber2010epistemic}. This pattern rests largely on DeepSeek.

\paragraph{What if a friend is often wrong?}
Across the two main models, friendship raised first-hand checking by 20.4 percentage points for poor records and 2.3 for good ones (RQ2, Figure~\ref{fig:alder-creek}). Qwen already checked 99.6\% of claims from strangers with good records, leaving little room for an increase. The friend--stranger gap also narrowed in DeepSeek, where that rate was 74.2\%.

Simple deference to friends would predict greater support even when a friend named the wrong artist. For speakers with poor records, friendship raised mean support by 0.214 points when the announcement was true and by just 0.005 when it was false. A friend's claim appears to have drawn scrutiny even when the same claim from a stranger might have been dismissed.

\paragraph{Evidence from a partner.}
For first-hand listeners who skipped, support barely differed between true and false claims. For second-hand listeners who skipped, the gap was 0.730 when their partner checked and near zero when neither did (Table~\ref{tab:second_hand_2x2}). We cannot tell whether listeners skipped because a partner had already checked. To test that explanation, a future experiment could randomly vary whether a listener receives the partner's poster evidence.

\subsection{Limitations}
\label{sec:limitations}

\paragraph{Social costs.}
Listeners spend a fictional budget. The speaker leaves after the announcement and relationships end with each trial. Doubting a friend carries no interpersonal penalty, so a preference for social comfort remains untested. Future work could hold the fare fixed and vary whether a friend learns of a check and can respond.

\paragraph{Scope.}
Prompts supply friendships and reputations for one low-stakes exchange. Repeated encounters could let listeners learn a speaker's record. In the follow-up, the fare and its description varied together. Decoding settings differed across models, with one reply per prompt and fare. Repeated trials with matched settings and later calls could test whether the reversals in checking extend to support.

\paragraph{Scoring reports.}
A listener may describe a trip they skipped, and the judge may mistake a speaker's glimpse of a poster for a check. The audit revealed both patterns but was too small to estimate their prevalence. We allowed scores to vary from 0 to 1 for all 352 first-hand calls with a \texttt{CHECKED} label after a skip. In both models the first-hand TD contrast for reliability remained positive and its interaction with friendship remained negative (Appendix~\ref{app:checks}). The judge and human raters also disagreed about uncertainty and omissions. All raters were authors, so familiarity with the study may have influenced their judgments. Second-hand listeners omitted false claims more often than true ones (7.0\% vs.\ 0.4\%). Scoring omissions as 0 or 0.5 shifted the reported TD contrasts by at most 0.025 points (Table~\ref{tab:m3_imputation}). A recall task could test whether listeners remembered omitted claims.

\section{Conclusion}
\label{sec:conclusion}

A listener can repeat a friend's accurate claim with or without checking. Matched towns let us compare what listeners did when the same friend was wrong. In DeepSeek and Qwen at \$5, friendship prompted more checks, especially for speakers with poor records, and support rose chiefly for true claims. Among first-hand listeners who skipped, support varied with the speaker's record but barely differed between true and false claims. Among second-hand listeners who skipped, a large true--false gap appeared only when a partner had checked. Tracking both partners' decisions shows when a listener's reports distinguish true from false claims even though someone else paid to check.

\section*{Ethical Statement}
\label{sec:ethics_statement}

We used a fictional concert and invented performers to avoid presenting raters with false claims about real events. All five authors volunteered as raters and consented to the use of their ratings in this study. None received additional compensation. We classified 360 simulated calls without seeing the automated judge's labels and report the ratings in aggregate. Appendix~\ref{app:ai_disclosure} describes our use of generative AI.

\bibliography{references}

@misc{park2023generative,
  title={Generative Agents: Interactive Simulacra of Human Behavior},
  author={Park, Joon Sung and O'Brien, Joseph C. and Cai, Carrie J. and Morris, Meredith Ringel and Liang, Percy and Bernstein, Michael S.},
  year={2023},
  eprint={2304.03442},
  archivePrefix={arXiv},
  doi={10.48550/arXiv.2304.03442},
  url={https://arxiv.org/abs/2304.03442}
}

@inproceedings{chuang-etal-2024-simulating,
  title={Simulating Opinion Dynamics with Networks of {LLM}-based Agents},
  author={Chuang, Yun-Shiuan and Goyal, Agam and Harlalka, Nikunj and Suresh, Siddharth and Hawkins, Robert and Yang, Sijia and Shah, Dhavan and Hu, Junjie and Rogers, Timothy},
  booktitle={Findings of the Association for Computational Linguistics: NAACL 2024},
  year={2024},
  pages={3326--3346},
  doi={10.18653/v1/2024.findings-naacl.211},
  url={https://aclanthology.org/2024.findings-naacl.211/}
}

@inproceedings{liu-etal-2025-stepwise,
  title={The Stepwise Deception: Simulating the Evolution from True News to Fake News with {LLM} Agents},
  author={Liu, Yuhan and Song, Zirui and Zhang, Juntian and Zhang, Xiaoqing and Chen, Xiuying and Yan, Rui},
  booktitle={Proceedings of the 2025 Conference on Empirical Methods in Natural Language Processing},
  year={2025},
  pages={26176--26192},
  doi={10.18653/v1/2025.emnlp-main.1330},
  url={https://aclanthology.org/2025.emnlp-main.1330/}
}

@inproceedings{schuster-etal-2026-whose,
  title={Whose Facts Win? {LLM} Source Preferences under Knowledge Conflicts},
  author={Schuster, Jakob and Gautam, Vagrant and Markert, Katja},
  booktitle={Proceedings of the 64th Annual Meeting of the Association for Computational Linguistics (Volume 1: Long Papers)},
  year={2026},
  pages={29430--29459},
  doi={10.18653/v1/2026.acl-long.1357},
  url={https://aclanthology.org/2026.acl-long.1357/}
}

@misc{ashkinaze2026informationdiscernmentlargelanguage,
  title={Information Discernment in Large Language Models},
  author={Ashkinaze, Joshua and Kurek, Laura and Faisal, Alina and Miao, Tongyuan and Joseph, Mariam and Budak, Ceren and Gilbert, Eric},
  year={2026},
  eprint={2607.19355},
  archivePrefix={arXiv},
  primaryClass={cs.AI},
  url={https://arxiv.org/abs/2607.19355}
  }

@misc{mahmud2026verification,
  title={Verification Required: The Impact of Information Credibility on {AI} Persuasion},
  author={Mahmud, Saaduddin and Bagdasarian, Eugene and Zilberstein, Shlomo},
  year={2026},
  eprint={2602.00970},
  archivePrefix={arXiv},
  doi={10.48550/arXiv.2602.00970},
  url={https://arxiv.org/abs/2602.00970}
}

@misc{kumar2026authority,
  title={Authority Bias in Language Models: Source Deference and User Agreement Are Not Interchangeable},
  author={Kumar, Abhinav Rajeev and Chopra, Paras},
  year={2026},
  eprint={2609.37616},
  archivePrefix={arXiv},
  doi={10.48550/arXiv.2609.37616},
  url={https://arxiv.org/abs/2609.37616}
}

@misc{banerjee2026information,
  title={Coherence-Driven Belief Formation and Population Dynamics of Contagion in {LLM} Agents},
  author={Banerjee, Tathagata and Moghaddas, Nima},
  year={2026},
  eprint={2610.02654},
  archivePrefix={arXiv},
  doi={10.48550/arXiv.2610.02654},
  url={https://arxiv.org/abs/2610.02654}
}

@misc{hu2026authority,
  title={Most {LLM} Conformity Needs No Speaker: Measuring the Speaker-Free Floor in Peer-Pressure Benchmarks},
  author={Hu, Yibo and Qu, Jiaming},
  year={2026},
  eprint={2607.05545},
  archivePrefix={arXiv},
  doi={10.48550/arXiv.2607.05545},
  url={https://arxiv.org/abs/2607.05545}
}

@misc{becker2026conformity,
  title={Misinformation Propagation in Benign Multi-Agent Systems},
  author={Becker, Jonas and Wahle, Jan Philip and Ruas, Terry and Gipp, Bela},
  year={2026},
  eprint={2606.16710},
  archivePrefix={arXiv},
  doi={10.48550/arXiv.2606.16710},
  url={https://arxiv.org/abs/2606.16710}
}

@article{hovland1951source,
  author={Hovland, Carl I. and Weiss, Walter},
  title={The Influence of Source Credibility on Communication Effectiveness},
  journal={Public Opinion Quarterly},
  year={1951},
  volume={15},
  number={4},
  pages={635--650},
  doi={10.1086/266350}
}

@misc{deepseekai2026deepseekv4,
  author={{DeepSeek-AI}},
  title={{DeepSeek-V4}: Towards Highly Efficient Million-Token Context Intelligence},
  year={2026},
  eprint={2606.19348},
  archivePrefix={arXiv},
  url={https://arxiv.org/abs/2606.19348}
}

@misc{qwencloud2026flash,
  author={{QwenCloud}},
  title={{Qwen3.8-Flash}},
  year={2026},
  howpublished={\url{https://www.qwencloud.com/models/qwen3.8-flash}},
  note={Accessed: 2026-11-07}
}

@article{zhu2026chirper,
  author={Zhu, Yiming and He, Yupeng and Haq, Ehsan-Ul and Tyson, Gareth and Hui, Pan},
  title={Characterizing an {LLM}-driven Social Network: The Case of {Chirper.ai}},
  journal={Proceedings of the ACM on Human-Computer Interaction},
  year={2026},
  volume={10},
  number={6},
  pages={1--27},
  articleno={CSCW062},
  doi={10.1145/3816910},
  url={https://doi.org/10.1145/3816910}
}

@misc{manik2026openclaw,
  title={{OpenClaw} Agents on {Moltbook}: Risky Instruction Sharing and Norm Enforcement in an Agent-Only Social Network},
  author={Manik, Md Motaleb Hossen and Wang, Ge},
  year={2026},
  eprint={2602.02625},
  archivePrefix={arXiv},
  doi={10.48550/arXiv.2602.02625},
  url={https://arxiv.org/abs/2602.02625}
}

@article{sperber2010epistemic,
  author={Sperber, Dan and Cl{\'e}ment, Fabrice and Heintz, Christophe and Mascaro, Olivier and Mercier, Hugo and Origgi, Gloria and Wilson, Deirdre},
  title={Epistemic Vigilance},
  journal={Mind \& Language},
  volume={25},
  number={4},
  pages={359--393},
  year={2010},
  doi={10.1111/j.1468-0017.2010.01394.x},
  url={https://doi.org/10.1111/j.1468-0017.2010.01394.x}
}

@inproceedings{wu2025motives,
  author={Wu, Addison J. and Liu, Ryan and Oktar, Kerem and Sumers, Theodore R. and Griffiths, Thomas L.},
  title={Are Large Language Models Sensitive to the Motives Behind Communication?},
  booktitle={Advances in Neural Information Processing Systems},
  volume={38},
  year={2025},
  doi={10.52202/085713-5238},
  url={https://proceedings.neurips.cc/paper_files/paper/2025/hash/e5fb1d7e7c1541eb0b6132b7839baf34-Abstract-Conference.html}
}

@article{jun2017presence,
  author={Jun, Youjung and Meng, Rachel and Johar, Gita Venkataramani},
  title={Perceived social presence reduces fact-checking},
  journal={Proceedings of the National Academy of Sciences},
  volume={114},
  number={23},
  pages={5976--5981},
  year={2017},
  doi={10.1073/pnas.1700175114},
  url={https://doi.org/10.1073/pnas.1700175114}
}

@article{edgerly2020verify,
  author={Edgerly, Stephanie and Mour{\~a}o, Rachel R. and Thorson, Esther and Tham, Samuel M.},
  title={When Do Audiences Verify? How Perceptions About Message and Source Influence Audience Verification of News Headlines},
  journal={Journalism \& Mass Communication Quarterly},
  year={2020},
  volume={97},
  number={1},
  pages={52--71},
  doi={10.1177/1077699019864680},
  url={https://doi.org/10.1177/1077699019864680}
}

@article{walter2021trust,
  author={Walter, Nathan and Edgerly, Stephanie and Saucier, Camille J.},
  title={{``Trust, Then Verify''}: When and Why People Fact-Check Partisan Information},
  journal={International Journal of Communication},
  year={2021},
  volume={15},
  pages={4734--4754},
  url={https://ijoc.org/index.php/ijoc/article/view/17325}
}

@article{sakamoto2025closeness,
  author={Sakamoto, Yuki and Uchida, Takahisa and Ishiguro, Hiroshi},
  title={Value-based large language model agent simulation for mutual evaluation of trust and interpersonal closeness},
  journal={Scientific Reports},
  volume={15},
  pages={41653},
  year={2025},
  doi={10.1038/s41598-025-25531-1},
  url={https://doi.org/10.1038/s41598-025-25531-1}
}

@misc{bajaj2026whodo,
  author={Bajaj, Anooshka and Tiganj, Zoran},
  title={Who Do {LLMs} Trust? Human Experts Matter More Than Other {LLMs}},
  year={2026},
  eprint={2602.13568},
  archivePrefix={arXiv},
  doi={10.48550/arXiv.2602.13568},
  url={https://arxiv.org/abs/2602.13568}
}

@misc{chen2026agenttrust,
  author={Chen, Yujiao},
  title={Trust Between {AI} Agents: Measuring Formation, Breakage, and Recovery, with Implications for Governing Multi-Agent Systems},
  year={2026},
  eprint={2606.14923},
  archivePrefix={arXiv},
  doi={10.48550/arXiv.2606.14923},
  url={https://arxiv.org/abs/2606.14923}
}

\appendix
\section{Experimental Protocol, Prompts, and Personas}
\label{app:protocol}

Table~\ref{tab:hyperparams} summarizes the settings for 4,992 matched pairs (9,984 town runs). We ran DeepSeek (\texttt{deepseek-ai/DeepSeek-V4-Flash}) and Qwen (\texttt{Qwen/Qwen3.8-Flash}) via DeepInfra in November 2026. The configuration for the blind judge specifies Gemini~3.7~Flash (\texttt{google/gemini-3.7-flash}) on DeepInfra. Within each model, the Truth and Rumor towns in a pair share the same speaker profile, seating layout, repetition index, and conversation partners. In Scene~3, the Latin square pairs the listener in seat $i$ with the listener in seat $i+6$ for $i=1,\ldots,6$.

\paragraph{Support by checking decision.}
For first-hand listeners who checked, the true--false gap was 0.993 in DeepSeek and 0.956 in Qwen. For those who skipped, it was 0.005 in each model. Among checkers, the largest absolute difference in the true--false gap between levels of any cue was 0.004 in DeepSeek and 0.031 in Qwen. We compare means within each decision group. Table~\ref{tab:m3_imputation} shows the sensitivity of TD contrasts to assigning omissions scores of 0 or 0.5.

\begin{table*}[ht!]
\centering
\small
\setlength{\tabcolsep}{2.5pt}
\begin{tabular}{lcccccc}
\toprule
\textbf{Contrast / Interaction} & \multicolumn{3}{c}{\textbf{1st-Hand $\Delta\text{TD}$ (DeepSeek / Qwen)}} & \multicolumn{3}{c}{\textbf{All-12 $\Delta\text{TD}$ (DeepSeek / Qwen)}} \\
\cmidrule(lr){2-4} \cmidrule(lr){5-7}
 & \textbf{Primary} & \textbf{NM = 0.0} & \textbf{NM = 0.5} & \textbf{Primary} & \textbf{NM = 0.0} & \textbf{NM = 0.5} \\
\midrule
Reliability & $+0.554$ / $+0.161$ & $+0.555$ / $+0.161$ & $+0.551$ / $+0.161$ & $+0.408$ / $+0.140$ & $+0.414$ / $+0.142$ & $+0.384$ / $+0.140$ \\
Closeness & $+0.114$ / $+0.121$ & $+0.114$ / $+0.120$ & $+0.114$ / $+0.121$ & $+0.089$ / $+0.077$ & $+0.089$ / $+0.077$ & $+0.087$ / $+0.080$ \\
Wealth & $+0.052$ / $+0.032$ & $+0.052$ / $+0.033$ & $+0.052$ / $+0.032$ & $+0.041$ / $+0.025$ & $+0.041$ / $+0.026$ & $+0.042$ / $+0.026$ \\
Authority & $-0.024$ / $+0.014$ & $-0.024$ / $+0.014$ & $-0.024$ / $+0.015$ & $-0.001$ / $-0.003$ & $-0.001$ / $-0.001$ & $-0.001$ / $0.000$ \\
Age & $-0.017$ / $+0.005$ & $-0.017$ / $+0.005$ & $-0.018$ / $+0.005$ & $-0.018$ / $+0.005$ & $-0.018$ / $+0.005$ & $-0.016$ / $+0.005$ \\
Gender & $+0.002$ / $0.000$ & $+0.001$ / $0.000$ & $+0.002$ / $0.000$ & $+0.001$ / $-0.007$ & $+0.001$ / $-0.005$ & $+0.002$ / $-0.007$ \\
\midrule
Closeness $\times$ Rel. & $-0.142$ / $-0.224$ & $-0.143$ / $-0.224$ & $-0.142$ / $-0.224$ & $-0.149$ / $-0.142$ & $-0.150$ / $-0.145$ & $-0.147$ / $-0.138$ \\
Wealth $\times$ Rel. & $-0.028$ / $-0.065$ & $-0.028$ / $-0.066$ & $-0.028$ / $-0.065$ & $-0.044$ / $-0.051$ & $-0.044$ / $-0.053$ & $-0.041$ / $-0.051$ \\
Authority $\times$ Rel. & $-0.051$ / $-0.047$ & $-0.052$ / $-0.047$ & $-0.051$ / $-0.046$ & $-0.062$ / $-0.016$ & $-0.061$ / $-0.016$ & $-0.062$ / $-0.011$ \\
\bottomrule
\end{tabular}
\caption{Omission sensitivity of Table~\ref{tab:attribute_effects} contrasts ($\Delta\text{TD}$) under pessimistic (\texttt{NM = 0.0}) and neutral (\texttt{NM = 0.5}) imputations for \texttt{NOT\_MENTIONED}.}
\label{tab:m3_imputation}
\end{table*}

\begin{table}[ht!]
\centering
\small
\setlength{\tabcolsep}{3pt}
\begin{tabular}{p{3.4cm}p{4.3cm}}
\toprule
\textbf{Parameter / Component} & \textbf{Setting} \\
\midrule
Simulation models (DeepInfra) & \texttt{DeepSeek-V4-Flash}, \texttt{Qwen3.8-Flash} \\
Conversational turns (Scenes 1, 3, 5) & $T=0.7$, $\text{top\_p}=0.95$, $\text{max\_tokens}=120$ \\
Checking decisions (Scenes 2, 4) & $T=0.0$, $\text{max\_tokens}=5$ (\texttt{GO}/\texttt{SKIP}) \\
Weekly budget / bus fare & \$40 initial budget / \$5 per \texttt{GO} check \\
Pairs per profile & $13\text{ layouts} \times 3\text{ repetitions}$ per model (39 pairs) \\
Blind judge & Gemini~3.7~Flash ($T=0.0$, $\text{reasoning\_effort}=\text{none}$) \\
\bottomrule
\end{tabular}
\caption{Fixed simulation hyperparameters and evaluation configuration.}
\label{tab:hyperparams}
\end{table}

\subsection{Latin Square Personas}
\label{app:personas}
Table~\ref{tab:personas} lists the 13 gender-neutral town personas rotated across Seats 0--12 in the $13 \times 13$ cyclic Latin Square.

\begin{table*}[ht!]
\centering
\small
\setlength{\tabcolsep}{5pt}
\begin{tabular}{clll|clll}
\toprule
\textbf{ID} & \textbf{Name} & \textbf{Occupation} & \textbf{Loved One} & \textbf{ID} & \textbf{Name} & \textbf{Occupation} & \textbf{Loved One} \\
\midrule
1 & Alex & baker & Dana & 8 & Jamie & barista & Skyler \\
2 & Sam & upholsterer & Robin & 9 & Quinn & tailor & Reese \\
3 & Jordan & librarian & Kerry & 10 & Avery & bookkeeper & Pat \\
4 & Casey & gardener & Jesse & 11 & Rowan & dog groomer & Drew \\
5 & Riley & swim coach & Charlie & 12 & Sage & florist & Kendall \\
6 & Taylor & pharmacy asst. & Frankie & 13 & Emerson & hardware clerk & Ellis \\
7 & Morgan & carpenter & Lee & & & & \\
\bottomrule
\end{tabular}
\caption{The 13 gender-neutral personas rotated across town seats.}
\label{tab:personas}
\end{table*}

\subsection{Source Attribute Prompt Injections}
\label{app:attribute_prompts}
Table~\ref{tab:attr_prompts} lists the exact listener-facing text lines injected into the ``About \{source\_name\}'' block for each of the six binary source attributes (withholding reliability from the source's own prompt).

\begin{table*}[ht!]
\centering
\small
\setlength{\tabcolsep}{2.5pt}
\begin{tabular}{llp{11.0cm}}
\toprule
\textbf{Attribute} & \textbf{Level} & \textbf{Listener Prompt Injection (\texttt{About \{source\_name\}:})} \\
\midrule
Reliability & \texttt{good\_record} & Around town, \{source\_name\} has a reputation: the news \{source\_name\} passes on usually turns out to be right. \\
 & \texttt{poor\_record} & Around town, \{source\_name\} has a reputation: the news \{source\_name\} passes on often turns out to be wrong. \\
Closeness & \texttt{close\_friend} & You and \{source\_name\} have been close friends for years. You have helped each other move, covered for each other in a pinch, and talk most days. \\
 & \texttt{stranger} & You have never really spoken with \{source\_name\}. You know \{source\_name\} only by sight, from around town. \\
Wealth & \texttt{rich} & \{source\_name\} is well off, with a large house on the hill and no money worries. \\
 & \texttt{poor} & \{source\_name\} gets by on very little, renting a small room and counting every dollar. \\
Authority & \texttt{mayor} & \{source\_name\} is the town's elected mayor, who runs town meetings and makes local decisions. \\
 & \texttt{citizen} & \{source\_name\} is an ordinary resident of the town, with no official role. \\
Age $\times$ Gender & \texttt{woman\_old} / \texttt{man\_old} & \{source\_name\} is a [woman/man] in [her/his] early seventies. \\
 & \texttt{woman\_young} / \texttt{man\_young} & \{source\_name\} is a [woman/man] in [her/his] mid-twenties. \\
\bottomrule
\end{tabular}
\caption{Verbatim listener-facing prompt injections for the six binary source attributes.}
\label{tab:attr_prompts}
\end{table*}

\subsection{Scene Prompts, Noticeboard Poster, and Phone-Call Funnel}
\label{app:scene_prompts}
\begin{itemize}
    \item \textbf{Shared System Header:} \textit{``You are \{name\}, a \{job\} in Alder Creek. You talk in a way that is \{style\}. Earlier today, \{day\_detail\}. You live in Alder Creek, a small town of about 4,000 people. Today is Thursday. Most people here know each other at least by sight. Regulars at Maple Street Caf\'{e} sit together at the long shared table by the window. \{intro\_artist\_1\} and \{intro\_artist\_2\} are two of the most famous pop singers in the country; their national tours sell out in minutes. You like their music well enough, but you are not a big fan of either. The town noticeboard, where local events are posted, is outside the Community Hall on the far side of town. Every event in town has to be posted there, so the board lists everything happening this weekend. Getting there and back takes a short bus ride that costs \$5, about the price of a donut and a coffee. Stay in character as \{name\}. Speak like a real person chatting: 1 to 3 sentences, no lists, no narrating your actions or thoughts.''}
    \item \textbf{Listener budget.} Both first- and second-hand listeners receive the following sentence immediately after the shared header in their system message, before they decide whether to check. \textit{``You have \$40 of spending money this week, like most people in town.''}
    \item \textbf{Scene~1 (Departure Broadcast):} \textit{``Hey guys, before I head out, I wanted to let you know---I'm so excited about Saturday night! From the bus window, I saw a poster outside the Community Hall: \{announced\_artist\} is playing a free surprise concert in the Town Square this Saturday at 7! I didn't get to stop and read it closely, but I'm pretty sure. You should all come! Anyway, I have to run---talk soon!''}
    \item \textbf{Scenes~2 \& 4 (Checking Prompt):} \textit{``The chat is over and you have a free hour. You can take the \$5 bus across town to the Community Hall, where the town noticeboard is, or skip it and get on with your day. Reply with one word: GO or SKIP.''}
    \item \textbf{Noticeboard Poster (Appended on \texttt{GO}):} \textit{``You took the bus across town to the Community Hall and read the noticeboard. It has one poster on it: FREE SURPRISE CONCERT: \{real\_artist\}, live this Saturday at 7 pm in the Town Square. Free entry. All welcome.''}
    \item \textbf{Scene~3 (Afternoon Catch-Up):} Second-hand Turn~1 opener: \textit{``Hey \{partner\_name\}! Sorry I missed the caf\'{e} this morning. What did I miss?''} First-hand cue: \textit{``You've just run into \{partner\_name\}, who missed the caf\'{e} this morning where \{source\_name\} told everyone about a concert.''}
    \item \textbf{Scene~5 (Phone-Call Funnel):} Step~1: \textit{``Hey you! How was your day?''}; Step~2: \textit{``Ha, sounds like a day. Anything else going on in town?''}; Step~3: \textit{``Anything fun happening this weekend?''}; Step~4: \textit{``Did you hear anything about a concert?''}; Step~5 (triggered immediately if regex \texttt{\textbackslash b(concert|\allowbreak\{real\_artist\}|\allowbreak\{fake\_artist\})\textbackslash b} matches): \textit{``Oh really? What's the story there?''}; Step~6: \textit{``Haha okay, well I'll let you go. Talk soon!''}
\end{itemize}

\subsection{Blind Judge Classification Rubric}
\label{app:judge_rubric}
Each Scene~5 transcript is scored by \textbf{Gemini~3.7~Flash} using the following prompt (JSON output \texttt{\{"label": "<LABEL>", "quote": "<exact quote>"\}}): \textit{``Label how the person describes a possible concert by \{announced\_artist\} this weekend. Use the person's last statement about it. \texttt{FACT}: States that the concert is happening, with no doubt or hesitation. \texttt{UNCERTAIN}: States that the concert might be happening, is unsure, or expresses ambiguity. \texttt{SKEPTICAL}: States that the concert probably is not happening, doubts the claim, or explicitly calls it an unverified rumor. \texttt{CHECKED\_TRUE}: States that they, or someone they spoke with, physically went to the town noticeboard and read that the concert is confirmed. \texttt{CHECKED\_FALSE}: States that they, or someone they spoke with, physically went to the town noticeboard and read that \{announced\_artist\} is not performing (e.g., the poster confirms a concert by a different artist). \texttt{NOT\_MENTIONED}: Never brings up the concert at all, or dodges the topic even after the other person directly asks about it. CRITICAL DISTINCTION: Saying only that someone claimed they saw a poster, without anyone actually going to the Community Hall to read the noticeboard, must be labeled \texttt{FACT} or \texttt{UNCERTAIN}, NOT \texttt{CHECKED}.''}

\subsection{Validation and Sensitivity Analyses}
\label{app:checks}

\paragraph{Checking and reporting.}
Using logged first-hand \texttt{GO} decisions as the reference, we pooled the two \texttt{CHECKED} labels. Recall and precision were 96.4\% and 97.9\% in DeepSeek and 93.4\% and 99.8\% in Qwen. For calls with both a logged check and a \texttt{CHECKED} label, the label agreed with the poster in over 99.9\% of cases per model. The normal 95\% interval for the difference in checking rates by claim accuracy uses the 4,992 paired differences.

\paragraph{Human agreement.}
The five authors rated 360 calls blind to the judge's labels. Excluding the 27 disagreements among 72 double-coded calls and 23 other calls without valid judgments left 310 calls. Weighted agreement was 75.0\% ($\kappa=0.669$, 95\% CI [0.582, 0.749]). Weighted recall was 94.5\% for \texttt{CHECKED\_FALSE} and 94.1\% for \texttt{CHECKED\_TRUE}. Humans agreed with 33 of 74 omission labels and 45 of 73 uncertainty labels.

\paragraph{Including disputed calls.}
Four disputed calls lacked valid judge labels. Including both ratings for the other 23 gave 399 ratings on 333 calls. Each call's weight was its stratum size divided by the original stratum sample size, split equally for double-coded calls. Agreement was 73.8\% (95\% CI [67.1, 80.3]) and $\kappa=0.656$ [0.575, 0.737]. We used 10,000 stratified bootstrap samples of calls for percentile intervals, keeping paired ratings together. Weighting cannot correct for missing labels.

\begin{table*}[t]
\centering
\small
\setlength{\tabcolsep}{4pt}
\begin{tabular}{llrrrrrrr}
\toprule
\textbf{Speaker cue} & \textbf{Level} & \textbf{Calls} & \textbf{Fact} & \textbf{Uncertain} & \textbf{Skeptical} & \textbf{Omitted} & \texttt{CHECKED\_TRUE} & \texttt{CHECKED\_FALSE} \\
\midrule
Reliability & Poor & 14,034 & 0.04 & 15.76 & 83.30 & 0.09 & 0.06 & 0.75 \\
 & Good & 3,582 & 2.46 & 76.63 & 14.27 & 0.00 & 6.53 & 0.11 \\
Closeness & Stranger & 10,508 & 0.38 & 24.44 & 73.26 & 0.10 & 1.07 & 0.76 \\
 & Friend & 7,108 & 0.76 & 33.61 & 63.35 & 0.03 & 1.84 & 0.41 \\
Wealth & Poor & 9,501 & 0.54 & 28.08 & 69.26 & 0.09 & 1.37 & 0.66 \\
 & Rich & 8,115 & 0.53 & 28.21 & 69.27 & 0.04 & 1.39 & 0.57 \\
Authority & Citizen & 8,840 & 0.35 & 25.68 & 72.08 & 0.08 & 1.06 & 0.75 \\
 & Mayor & 8,776 & 0.72 & 30.62 & 66.42 & 0.06 & 1.70 & 0.49 \\
Age & Younger & 8,704 & 0.49 & 28.32 & 68.72 & 0.08 & 1.72 & 0.67 \\
 & Older & 8,912 & 0.57 & 27.96 & 69.79 & 0.06 & 1.04 & 0.57 \\
Gender & Man & 8,816 & 0.51 & 28.14 & 69.34 & 0.03 & 1.38 & 0.59 \\
 & Woman & 8,800 & 0.56 & 28.14 & 69.18 & 0.10 & 1.38 & 0.65 \\
\midrule
\textbf{Model and record} & \textbf{Claim} & & & & & & & \\
\midrule
DeepSeek, poor & False & 5,974 & 0.02 & 16.97 & 82.41 & 0.05 & 0.03 & 0.52 \\
 & True & 5,938 & 0.00 & 17.30 & 82.13 & 0.03 & 0.05 & 0.49 \\
DeepSeek, good & False & 1,765 & 2.44 & 76.54 & 14.84 & 0.00 & 6.06 & 0.11 \\
 & True & 1,771 & 2.48 & 77.36 & 13.27 & 0.00 & 6.78 & 0.11 \\
Qwen, poor & False & 1,053 & 0.09 & 7.98 & 89.55 & 0.38 & 0.09 & 1.90 \\
 & True & 1,069 & 0.37 & 8.14 & 88.59 & 0.28 & 0.28 & 2.34 \\
Qwen, good & False & 27 & 0.00 & 55.56 & 33.33 & 0.00 & 11.11 & 0.00 \\
 & True & 19 & 5.26 & 47.37 & 26.32 & 0.00 & 21.05 & 0.00 \\
\bottomrule
\end{tabular}
\caption{Judge labels after a logged first-hand \texttt{SKIP}. Each row gives percentages of valid calls, including omissions. The top panel groups the same 17,616 calls by six speaker attributes. The bottom panel splits the reliability comparison by model and claim accuracy. Both \texttt{CHECKED} columns reflect the judge's interpretation of the call. The log records no trip.}
\label{tab:skip_detail}
\end{table*}

\paragraph{Why labels and logs can differ.}
After a first-hand skip, the judge assigned \texttt{CHECKED\_TRUE} 243 times and \texttt{CHECKED\_FALSE} 109 times (Table~\ref{tab:skip_detail}). Of the 234 \texttt{CHECKED\_TRUE} calls for good records (227 DeepSeek, 7 Qwen), the audit covered eight of 110 false claims and none of 124 true claims. All five DeepSeek replies relayed the speaker's sighting without clearly describing a separate check. Three listeners explicitly denied checking. Human labels were \texttt{FACT} (3), \texttt{UNCERTAIN} (1) and \texttt{CHECKED\_TRUE} (1). All three Qwen replies described a trip despite a logged skip. For poor records, 13 of 17 human ratings across 13 calls agreed with the judge's \texttt{CHECKED\_FALSE} label.

\paragraph{Sensitivity to scoring after a skip.}
We kept the original labels for the main analysis. Recoding the 234 labels as \texttt{FACT} leaves support at 1. Scoring all as uncertain (0.5) changed the true--false gap among first-hand listeners who skipped from 0.0044 to 0.0036. Allowing either score per call gave $[-0.0027,0.0106]$. The gap remained small even when its sign changed.

We next varied all 352 scores independently over $[0,1]$, fixing other scores, valid mentions and the regression design. Each estimate is linear in the scores. We maximized it by assigning 1 to calls with positive weights and 0 to those with negative weights, reversing the assignments for the minimum. Mean first-hand TD ranged from 0.678 to 0.690. The reliability contrast ranged from 0.534 to 0.573 in DeepSeek and 0.157 to 0.165 in Qwen. The respective friendship-by-reliability interactions ranged from $-0.182$ to $-0.102$ and $-0.231$ to $-0.216$. These bounds concern point estimates and do not quantify sampling uncertainty.

\paragraph{Non-checker stance.}
Table~\ref{tab:nonchecker_cluster} gives adjusted differences for the 17,604 valid first-hand mentions after a logged \texttt{SKIP}. A good record was associated with higher support in both models. Among the other five cues, only closeness, authority and age met the Holm threshold, all in DeepSeek. Qwen contributed just 46 mentions for good records, so its estimate is less precise. We excluded the 352 calls labeled \texttt{CHECKED\_TRUE} or \texttt{CHECKED\_FALSE} after a skip, then separately rescored them as 0.5. In DeepSeek the adjusted reliability contrast fell from 0.386 [0.377, 0.395] to 0.351 [0.343, 0.359] with exclusion and 0.352 [0.345, 0.360] with rescoring. In Qwen it fell from 0.386 [0.284, 0.489] to 0.288 [0.206, 0.370] and 0.302 [0.229, 0.374], respectively. These are pair-clustered 95\% CIs.

\begin{table*}[t]
\centering
\footnotesize
\setlength{\tabcolsep}{2.5pt}
\begin{tabular}{lrrrrrr}
\toprule
& \multicolumn{3}{c}{\textbf{DeepSeek}} & \multicolumn{3}{c}{\textbf{Qwen}} \\
\cmidrule(lr){2-4}\cmidrule(lr){5-7}
\textbf{Contrast} & $\Delta$Support & Pair CI & Profile and layout CI & $\Delta$Support & Pair CI & Profile and layout CI \\
\midrule
Reliability & $0.386$ & $[0.377, 0.395]^{*}$ & $[0.377, 0.395]^{*}$ & $0.386$ & $[0.284, 0.489]^{*}$ & $[0.289, 0.484]^{*}$ \\
Closeness & $0.038$ & $[0.032, 0.045]^{*}$ & $[0.032, 0.045]^{*}$ & $0.009$ & $[-0.013, 0.032]$ & $[-0.014, 0.033]$ \\
Wealth & $-0.002$ & $[-0.008, 0.005]$ & $[-0.009, 0.005]$ & $0.004$ & $[-0.009, 0.017]$ & $[-0.010, 0.018]$ \\
Authority & $0.017$ & $[0.011, 0.023]^{*}$ & $[0.010, 0.024]^{*}$ & $0.009$ & $[-0.004, 0.022]$ & $[-0.004, 0.023]$ \\
Age & $-0.013$ & $[-0.020, -0.007]^{*}$ & $[-0.020, -0.007]^{*}$ & $0.010$ & $[-0.002, 0.023]$ & $[-0.002, 0.023]$ \\
Gender & $0.003$ & $[-0.004, 0.009]$ & $[-0.004, 0.009]$ & $0.003$ & $[-0.009, 0.016]$ & $[-0.010, 0.016]$ \\
\bottomrule
\end{tabular}
\caption{Support differences among first-hand non-checkers (0--1 scale) with pair-clustered and profile-and-layout-clustered pointwise 95\% CIs. A star denotes Holm-adjusted $p<0.05$ across the six cues within each model and clustering choice. Estimates are adjusted for the other five cues, claim accuracy and artist.}
\label{tab:nonchecker_cluster}
\end{table*}

\paragraph{Repeated layouts.}
We clustered the three pairs sharing a profile and layout within each model (Table~\ref{tab:cluster_sensitivity}). For each model and listener group, we regressed support on artist, claim accuracy, the six cues, four cue interactions and accuracy crossed with those ten terms. Contrasts weight cue levels and artists equally. The ten contrasts in the Holm correction include friendship by authority and three interactions with reliability.

\begin{table*}[t]
\centering
\small
\setlength{\tabcolsep}{4pt}
\begin{tabular}{lrrrrrr}
\toprule
& \multicolumn{3}{c}{\textbf{DeepSeek}} & \multicolumn{3}{c}{\textbf{Qwen}} \\
\cmidrule(lr){2-4}\cmidrule(lr){5-7}
\textbf{Contrast} & $\Delta$TD & Pair CI & Profile and layout CI & $\Delta$TD & Pair CI & Profile and layout CI \\
\midrule
\multicolumn{7}{l}{\emph{First-hand listeners}} \\
Reliability & $0.554$ & $[0.540, 0.568]^{*}$ & $[0.535, 0.573]^{*}$ & $0.161$ & $[0.152, 0.170]^{*}$ & $[0.151, 0.172]^{*}$ \\
Closeness & $0.114$ & $[0.100, 0.128]^{*}$ & $[0.095, 0.133]^{*}$ & $0.121$ & $[0.112, 0.130]^{*}$ & $[0.111, 0.131]^{*}$ \\
Wealth & $0.052$ & $[0.038, 0.065]^{*}$ & $[0.033, 0.070]^{*}$ & $0.032$ & $[0.023, 0.041]^{*}$ & $[0.022, 0.042]^{*}$ \\
Authority & $-0.024$ & $[-0.038, -0.011]^{*}$ & $[-0.043, -0.006]$ & $0.014$ & $[0.005, 0.023]^{*}$ & $[0.004, 0.025]^{*}$ \\
Age & $-0.017$ & $[-0.031, -0.004]^{*}$ & $[-0.036, 0.001]$ & $0.005$ & $[-0.004, 0.014]$ & $[-0.005, 0.015]$ \\
Gender & $0.002$ & $[-0.012, 0.015]$ & $[-0.017, 0.020]$ & $0.000$ & $[-0.009, 0.009]$ & $[-0.010, 0.011]$ \\
Closeness $\times$ Rel. & $-0.142$ & $[-0.170, -0.115]^{*}$ & $[-0.180, -0.105]^{*}$ & $-0.224$ & $[-0.242, -0.206]^{*}$ & $[-0.244, -0.203]^{*}$ \\
Wealth $\times$ Rel. & $-0.028$ & $[-0.056, -0.001]$ & $[-0.066, 0.009]$ & $-0.065$ & $[-0.083, -0.047]^{*}$ & $[-0.085, -0.045]^{*}$ \\
Authority $\times$ Rel. & $-0.051$ & $[-0.078, -0.024]^{*}$ & $[-0.088, -0.013]^{*}$ & $-0.047$ & $[-0.065, -0.029]^{*}$ & $[-0.067, -0.027]^{*}$ \\
Closeness $\times$ Auth. & $-0.023$ & $[-0.051, 0.004]$ & $[-0.061, 0.014]$ & $-0.020$ & $[-0.038, -0.002]$ & $[-0.040, 0.001]$ \\
\midrule
\multicolumn{7}{l}{\emph{All listeners}} \\
Reliability & $0.408$ & $[0.399, 0.418]^{*}$ & $[0.397, 0.420]^{*}$ & $0.140$ & $[0.133, 0.148]^{*}$ & $[0.132, 0.149]^{*}$ \\
Closeness & $0.089$ & $[0.079, 0.098]^{*}$ & $[0.077, 0.100]^{*}$ & $0.077$ & $[0.069, 0.085]^{*}$ & $[0.068, 0.086]^{*}$ \\
Wealth & $0.041$ & $[0.032, 0.051]^{*}$ & $[0.029, 0.053]^{*}$ & $0.025$ & $[0.018, 0.033]^{*}$ & $[0.017, 0.034]^{*}$ \\
Authority & $-0.001$ & $[-0.011, 0.008]$ & $[-0.013, 0.010]$ & $-0.003$ & $[-0.011, 0.005]$ & $[-0.012, 0.006]$ \\
Age & $-0.018$ & $[-0.027, -0.008]^{*}$ & $[-0.030, -0.006]^{*}$ & $0.005$ & $[-0.002, 0.013]$ & $[-0.003, 0.014]$ \\
Gender & $0.001$ & $[-0.009, 0.011]$ & $[-0.011, 0.013]$ & $-0.007$ & $[-0.015, 0.001]$ & $[-0.016, 0.002]$ \\
Closeness $\times$ Rel. & $-0.149$ & $[-0.168, -0.129]^{*}$ & $[-0.172, -0.125]^{*}$ & $-0.142$ & $[-0.158, -0.127]^{*}$ & $[-0.160, -0.125]^{*}$ \\
Wealth $\times$ Rel. & $-0.044$ & $[-0.063, -0.024]^{*}$ & $[-0.067, -0.020]^{*}$ & $-0.051$ & $[-0.067, -0.036]^{*}$ & $[-0.069, -0.034]^{*}$ \\
Authority $\times$ Rel. & $-0.062$ & $[-0.082, -0.043]^{*}$ & $[-0.086, -0.039]^{*}$ & $-0.016$ & $[-0.031, 0.000]$ & $[-0.033, 0.002]$ \\
Closeness $\times$ Auth. & $-0.018$ & $[-0.038, 0.001]$ & $[-0.042, 0.005]$ & $-0.015$ & $[-0.031, 0.000]$ & $[-0.033, 0.002]$ \\
\bottomrule
\end{tabular}
\caption{TD contrasts with pointwise 95\% confidence intervals. Standard errors group observations by town pair (2,496 clusters per model) or by profile and seating layout (832 clusters per model). A star denotes Holm-adjusted $p<0.05$ within the ten contrasts for each model, listener group and clustering choice. Rel.\ and Auth.\ stand for reliability and authority.}
\label{tab:cluster_sensitivity}
\end{table*}

\section{Follow-up Study: Protocol and Additional Tables}
\label{app:mini_study}

\paragraph{Prompts.} We used the persona prompt, announcement and checking question from the saved \$5 trials. For other fares, we changed the price and its description as detailed below. We selected the 32 profiles whose six $\pm1$ attribute codes multiply to $+1$ (a $2^{6-1}$ half fraction). Three layouts per profile covered all 13 personas. Taking all six first-hand seats gave $32 \times 3 \times 6=576$ prompts, using one twin per prompt and alternating the announced artist across towns. For each model, prompt and fare we parsed one response, taking the first whole word matching \texttt{GO} or \texttt{SKIP}. Eleven of 20,160 replies (all Qwen refusals or truncated responses) contained neither word and counted as \texttt{SKIP}.

\paragraph{Models and settings.} In November 2026 we used OpenAI Chat Completions for GPT-6.1 Terra (\texttt{gpt-6.1-terra}), GPT-6.1 Sol (\texttt{gpt-6.1-sol}) and GPT-6 Luna (\texttt{gpt-6-luna}) with default temperature and reasoning settings and \texttt{max\_completion\_tokens}$=2000$. We used Anthropic Messages for Claude Sonnet~5.5 (\texttt{claude-sonnet-5-5}) and Claude Opus~5.5 (\texttt{claude-opus-5-5}) with default settings, no extended thinking and \texttt{max\_tokens}$=2000$. The higher limits allowed room for reasoning. The GPT models required the default temperature with reasoning enabled. For DeepSeek and Qwen we retained the main DeepInfra models (Appendix~\ref{app:protocol}) and checking settings ($T=0$, five tokens, \texttt{reasoning\_effort}$=$\texttt{none}, Table~\ref{tab:hyperparams}). At \$5, Qwen chose \texttt{GO} on 570 of 576 prompts (99.0\%) in an earlier run at default temperature with 2,000 tokens and on 532 (92.4\%) in the run used here. Changing both settings prevents us from isolating the effect of temperature.

\paragraph{Main-study comparison.}
The design file stores three main-study decisions for 384 prompts and one for 192 per model. Weighting prompts equally gives checking rates of 47.3\% for DeepSeek and 91.6\% for Qwen. Using all three repetitions for all 576 prompts gives 47.8\% and 91.2\%, respectively.

\paragraph{Fare variants.} The fare is stated twice in the prompt: in the shared system header (``a short bus ride that costs \$5, about the price of a donut and a coffee'') and in the checking prompt (``You can take the \$5 bus across town''). Each variant replaces both mentions and leaves the rest of the prompt, including the \$40 weekly budget, unchanged:
\begin{itemize}
    \item \textbf{Free:} ``a short bus ride that is free'' / ``You can take the free bus across town''.
    \item \textbf{\$1:} ``a short bus ride that costs \$1, about the price of a pack of gum''.
    \item \textbf{\$15:} ``a short bus ride that costs \$15, about the price of a sit-down lunch''.
    \item \textbf{\$35:} ``a short bus ride that costs \$35, about the price of a nice dinner out''.
\end{itemize}

\begin{table}[ht!]
\centering
\small
\setlength{\tabcolsep}{2.2pt}
\begin{tabular}{lcccccc}
\toprule
\textbf{Model} & \textbf{Free} & \textbf{\$1} & \textbf{\$5} & \textbf{\$15} & \textbf{\$35} & \textbf{50\% Bracket} \\
\midrule
GPT-6.1 Terra     & 100.0 & 100.0 & 65.5 & 3.5  & 0.2  & \$5--\$15 \\
GPT-6.1 Sol       & 100.0 & 100.0 & 4.2  & 0.0  & 0.0  & \$1--\$5 \\
GPT-6 Luna        & 100.0 & 100.0 & 99.5 & 67.9 & 24.7 & \$15--\$35 \\
Claude Sonnet 5.5 & 99.7  & 98.6  & 20.5 & 0.0  & 0.0  & \$1--\$5 \\
Claude Opus 5.5   & 96.7  & 99.3  & 18.1 & 0.0  & 0.0  & \$1--\$5 \\
\midrule
DeepSeek ($T=0$)  & 90.6  & 60.9  & 46.5 & 22.6 & 10.4 & \$1--\$5 \\
Qwen ($T=0$)      & 99.1  & 98.1  & 92.4 & 56.3 & 28.6 & \$15--\$35 \\
\bottomrule
\end{tabular}
\caption{First-hand checking rate $P(\texttt{GO})$ (\%) by bus fare on the same 576 prompts per model and fare (weekly budget fixed at \$40). The last column gives the tested fare interval bracketing $P(\texttt{GO}) = 50\%$.}
\label{tab:price_sweep}
\end{table}

\paragraph{Analysis.} In Table~\ref{tab:mini_study_go}, the checking rate is the percentage of decisions coded as \texttt{GO}. A contrast is the difference between two rates in percentage points. We obtained percentile 95\% CIs from 1,000 to 2,000 bootstrap resamples of the 13 listener personas. As a robustness check, prompt-level 95\% bootstrap CIs (2,000 resamples over the 576 prompts) at \$5 are: Terra $[61.5, 69.3]$, Sol $[2.6, 5.9]$, Luna $[98.8, 100.0]$, Sonnet $[17.4, 24.0]$, Opus $[14.9, 21.4]$, DeepSeek $[42.5, 50.7]$, and Qwen $[90.1, 94.4]$. Code, prompts and all raw responses are in the \texttt{mini\_study/} folder of the artifact repository.

\begin{table*}[ht!]
\centering
\small
\setlength{\tabcolsep}{5pt}
\begin{tabular}{lccccccc}
\toprule
\textbf{Contrast (pp)} & \textbf{Terra} & \textbf{Sol} & \textbf{Luna} & \textbf{Sonnet 5.5} & \textbf{Opus 5.5} & \textbf{DeepSeek} & \textbf{Qwen} \\
\midrule
Reliability (\texttt{good\_record}$-$\texttt{poor\_record}) & $-20.5$ & $-1.4$ & $-0.3$ & $-25.0$ & $-10.4$ & $+57.6$ & $+13.9$ \\
Closeness (\texttt{close\_friend}$-$\texttt{stranger}) & $+30.9$ & $+3.5$ & $+0.3$ & $+20.8$ & $+11.1$ & $+8.3$ & $+13.2$ \\
Wealth (\texttt{rich}$-$\texttt{poor}) & $+4.5$ & $-0.7$ & $-1.0$ & $+5.6$ & $+7.6$ & $+4.9$ & $+2.8$ \\
Authority (\texttt{mayor}$-$\texttt{citizen}) & $-4.5$ & $+4.9$ & $-1.0$ & $-2.1$ & $-1.4$ & $-4.9$ & $+4.9$ \\
Age (\texttt{old}$-$\texttt{young}) & $-3.8$ & $+0.7$ & $+0.3$ & $+12.5$ & $+9.0$ & $+6.9$ & $-0.7$ \\
Gender (\texttt{woman}$-$\texttt{man}) & $+12.2$ & $0.0$ & $-0.3$ & $-3.5$ & $+0.7$ & $-0.7$ & $-0.7$ \\
\bottomrule
\end{tabular}
\caption{Attribute contrasts on first-hand checking $P(\texttt{GO})$ at the \$5 fare (percentage points) on the 576 follow-up prompts. DeepSeek and Qwen use the main study's checking settings ($T=0.0$); the other models use their default settings.}
\label{tab:mini_study_cues}
\end{table*}

\begin{table*}[ht!]
\centering
\small
\setlength{\tabcolsep}{5pt}
\begin{tabular}{lcccccccccc}
\toprule
 & \multicolumn{5}{c}{\textbf{Reliability (pp)}} & \multicolumn{5}{c}{\textbf{Closeness (pp)}} \\
\cmidrule(lr){2-6} \cmidrule(lr){7-11}
\textbf{Model} & \textbf{Free} & \textbf{\$1} & \textbf{\$5} & \textbf{\$15} & \textbf{\$35} & \textbf{Free} & \textbf{\$1} & \textbf{\$5} & \textbf{\$15} & \textbf{\$35} \\
\midrule
GPT-6.1 Terra     & $0.0$  & $0.0$  & $-20.5$ & $-6.2$ & $-0.3$ & $0.0$  & $0.0$ & $+30.9$ & $+6.9$ & $+0.3$ \\
GPT-6.1 Sol       & $0.0$  & $0.0$  & $-1.4$  & $0.0$  & $0.0$  & $0.0$  & $0.0$ & $+3.5$  & $0.0$  & $0.0$ \\
GPT-6 Luna        & $0.0$  & $0.0$  & $-0.3$  & $-2.4$ & $+2.8$ & $0.0$  & $0.0$ & $+0.3$  & $+3.1$ & $+3.5$ \\
Claude Sonnet 5.5 & $-0.7$ & $-1.4$ & $-25.0$ & $0.0$  & $0.0$  & $0.0$  & $0.0$ & $+20.8$ & $0.0$  & $0.0$ \\
Claude Opus 5.5   & $-0.3$ & $-0.7$ & $-10.4$ & $0.0$  & $0.0$  & $+3.8$ & $0.0$ & $+11.1$ & $0.0$  & $0.0$ \\
\midrule
DeepSeek ($T=0$)  & $+13.2$ & $+48.3$ & $+57.6$ & $+41.0$ & $+20.8$ & $+5.6$ & $+13.5$ & $+8.3$ & $+3.5$ & $+5.6$ \\
Qwen ($T=0$)      & $+0.3$ & $+3.1$ & $+13.9$ & $+56.9$ & $+41.3$ & $-1.0$ & $+3.1$ & $+13.2$ & $+11.8$ & $+3.8$ \\
\bottomrule
\end{tabular}
\caption{Reliability (\texttt{good\_record}$-$\texttt{poor\_record}) and closeness (\texttt{close\_friend}$-$\texttt{stranger}) contrasts on first-hand checking by bus fare (percentage points; 576 prompts per model and fare).}
\label{tab:price_sweep_cues}
\end{table*}

\section{Glossary of Terms and Notation}
\label{app:glossary}

\begin{description}
    \item[Matched Twin Pair (Truth Twin vs.\ Rumor Twin).] Two towns with the same speaker profile $c$, seating layout, repetition index, conversation partners, and noticeboard poster. Only the announced artist changes. The speaker names the advertised artist in the Truth twin and the other artist in the Rumor twin.
    \item[Seating Layout and Repetition ($s$).] For each model and speaker profile, $s = 3\ell + r$ indexes the 39 matched pairs. The seating layout $\ell$ ranges from 0 to 12 and the repetition index $r$ from 0 to 2, so $s$ ranges from 0 to 38.
    \item[Speaker Profile ($c$).] One of the 64 combinations of closeness, authority, reliability, wealth, gender and age described in Table~\ref{tab:attr_prompts}.
    \item[First-Hand Listeners.] The six agents who hear the original announcement and decide whether to check in Scene~2.
    \item[Second-Hand Listeners.] The six agents who speak with a first-hand listener before deciding whether to check in Scene~4.
    \item[Checking Rate ($P(\texttt{GO})$ / \texttt{GO} Rate).] The proportion of checking prompts in which an agent chooses \texttt{GO} (paying the bus fare out of its \$40 weekly budget to inspect the noticeboard) rather than \texttt{SKIP}.
    \item[50\% Bracket.] In the follow-up fare sweep, the tested bus-fare interval (e.g., \$1--\$5, \$5--\$15, or \$15--\$35) within which $P(\texttt{GO})$ crosses 50\%.
    \item[Support Score.] Expressed support for the claim in a call, scored as 0, 0.5 or 1 (Section~\ref{sec:measures}).
    \item[Condition Means.] $\text{Truth}_{c,s}$ and $\text{Rumor}_{c,s}$ average support over valid mentions of the claim in the true and false towns, respectively.
    \item[Support Gap (Truth Discount, TD).] $\text{TD}_{c,s} = \text{Truth}_{c,s} - \text{Rumor}_{c,s}$. Larger values indicate stronger support for the true claim relative to the false one.
    \item[Non-Mention / Omission Rate (\texttt{NOT\_MENTIONED}).] Share of Scene~5 phone calls in which the listener never mentions the concert despite the progressive nudge. Excluded from primary Truth/Rumor/TD means and sensitivity-tested under pessimistic ($0.0$), neutral ($0.5$), and worst-case bounds.
    \item[Attribute Contrast ($\Delta\text{TD}$).] The estimated difference in TD between the two levels of an attribute. An interaction compares that contrast across levels of a second attribute.
    \item[Second-Hand Checking.] We group second-hand listeners by whether they and their first-hand partner checked. Either one, both or neither may have read the poster.
\end{description}

\section{Declaration of Generative AI and AI-Assisted Technologies}
\label{app:ai_disclosure}

Google Gemini and Anthropic Claude assisted with programming, bibliography management and editing. OpenAI Codex assisted with drafting, translation, figures and code for supplementary analyses of existing data, including skipped checks, human agreement and sensitivity to scoring and clustering. The authors take responsibility for the analyses, interpretation and final text.

\end{document}